\documentclass[aps,prb,twocolumn,superscriptaddress,showpacs,floatfix]{revtex4-2}
\usepackage{amsfonts}
\usepackage{upgreek}
\usepackage{braket}
\usepackage{verbatim}
\usepackage{xr}
\usepackage{enumitem}
\usepackage{amsmath}
\usepackage{graphicx}
\usepackage{epsfig}
\usepackage{bm}
\usepackage{bbold}
\usepackage{amssymb}
\usepackage{color}
\usepackage[normalem]{ulem}  %

\begin{document}

\title{Binarized optical memory on a dyad of polarized non-equilibrium exciton-polariton condensates}

\author{A.~N.~Osipov}
\affiliation{Department of Physics, ITMO University, Saint~Petersburg 197101, Russia}

\author{I.~Yu.~Chestnov}
\affiliation{Department of Physics, ITMO University, Saint~Petersburg 197101, Russia}

\author{A.~Kudlis}
\affiliation{Science Institute, University of Iceland, Dunhagi 3, IS-107 Reykjavik, Iceland}

\author{P. G. Lagoudakis}
\affiliation{Hybrid Photonics laboratory, Skolkovo institute of Science and technology, territory of innovation center Skolkovo, Bolshoy Boulevard 30, Building 1, Moscow 121205,
Russia.}

\author{I.~G.~Savenko}
\affiliation{Guangdong Technion -- Israel Institute of Technology, 241 Daxue Road, Shantou, Guangdong, China, 515063}
\affiliation{Guangdong Provincial Key Laboratory of Materials and Technologies for Energy Conversion, Guangdong Technion-Israel Institute of Technology, Shantou, Guangdong 515063, China}

\author{I.~A.~Shelykh}
\affiliation{Science Institute, University of Iceland, Dunhagi 3, IS-107 Reykjavik, Iceland}

\author{A.~V.~Yulin}
\affiliation{Department of Physics, ITMO University, Saint~Petersburg 197101, Russia}

\date{\today}

\begin{abstract}
Exciton-polaritons in semiconductor microcavities offer a versatile platform for optical computing. Here, we extend the analysis of interacting polarized polariton condensates to the highly non-equilibrium regime, where the coupling between spatially separated condensate droplets is governed by synchronization.
The TE-TM splitting pins the linear polarization either perpendicular or parallel to the line connecting the droplets.
In the non-equilibrium case, bistability between these two polarization states persists over a wide range of coupling conditions.
We propose an all-optical binary memory in which nonresonant control pulses switch between two states with orthogonal linear polarizations, enabling direct optical readout.
\end{abstract}

\maketitle
Exciton-polaritons combine fast optical response with strong interactions, making them a promising platform for optical computing and analog simulation~\cite{orfanakis2021ultralong,ferrier2011interactions,ballarini2013all,zasedatelev2019room,kavokin2022polariton,sannikov2024room,schneider2026universal,10.1063/1.4830007,berloff2017realizing,alyatkin2024antiferromagnetic,sanvitto2016road}. Above a critical pumping threshold, they form coherent nonequilibrium condensates~\cite{kasprzak2006bose,byrnes2014exciton,schneider2013electrically}, which can serve as interacting elements of an optical network. Advances in fabrication and optical pump shaping allow such condensates to be arranged in reconfigurable geometries~\cite{schneider2017exciton,Klembt2018,CristofoliniOptical2013,pickup2020synthetic,alyatkin2021quantum,alyatkin2025quantum}. In these networks, information can be associated with collective configurations, whose formation depends on the synchronization of the condensates through their mutual coupling~\cite{ohadi2016nontrivial,topfer2020time,cao2025polariton,osipov2026synchronization, PhysRevApplied.12.064028, RefKoRevivals}.

The range of accessible configurations expands when the polarization of each condensate is taken into account. The polarization can be controlled through the pump~\cite{gnusov2020optical} or the trap geometry~\cite{gnusov2021all,gnusov2024observation}, and can also emerge through spontaneous symmetry breaking~\cite{ohadi2015spontaneous}. In networks of coupled condensates, polarization-dependent interactions link the polarization of individual condensates to their collective configuration, enabling states with nontrivial polarization textures~\cite{Kudlis2025,Chestnov2025}. This interplay between polarization and synchronization has been investigated experimentally in a pair of coupled condensates~\cite{gnusov2021all}, the simplest system supporting a collective configuration.

The configurations supported by a network depend not only on its geometry and interactions, but also on its dynamics. In a conservative system, the ground-state configuration is governed by energy minimization~\cite{Kudlis2025}. Under continuous pumping and dissipation, however, several configurations can be dynamically stable under the same external conditions~\cite{PhysRevB.84.195308, PhysRevB.86.035413}. The resulting bistability allows the system to retain a selected state and to be switched to another by a tailored perturbation.

Bistability thus provides a natural basis for memory. Two stable states encode the bit values, and a control pulse writes the information by switching the system between them. After the pulse is removed, the selected state persists under the same sustaining conditions; the stored bit can then be read out through an observable that distinguishes the two states.

In this Letter, we predict polarization bistability in a minimal system of two interacting spinor polariton condensates in the nonequilibrium ballistic regime. TE–TM splitting pins their linear polarization either parallel or perpendicular to the axis connecting the condensates, and both configurations can be stable over a broad range of inter-condensate distances. To understand the origin of the bistability, we analyze the condensate dynamics using an effective model of coupled oscillators and show the role of time-delayed coupling. We then propose an all-optical memory protocol in which nonresonant control pulses switch between the two states, whose distinct polarizations allow the stored bit to be read out optically~\cite{sigurdsson2014information}.

\textit{Model}.---We describe the polariton condensate using the spinor driven-dissipative Gross–Pitaevskii equation coupled to a reservoir~\cite{wouters2007excitations,gnusov2020optical,gnusov2021all,PhysRevB.92.075305}: 
\begin{subequations}
\label{GP}
\begin{align}
    &i\hbar\partial_t \Psi_{\pm} = \Big[(1-i\Lambda)\frac{-\hbar^2\bm{\hat{\nabla}}^2}{2 m_p}  + g_R X_\pm +GP_{\pm} +\alpha_1|\Psi_{\pm}|^2 \\ 
    &+\alpha_2|\Psi_{\mp}|^2 +\frac{i\hbar}{2}(RX_{\pm} - \Gamma)\Big]\Psi_\pm - \Delta_{LT}(\hat{p}_x\mp i\hat{p}_y)^2\Psi_{\mp},  \notag  \\
    &\partial_t X_{\pm} = P_{\pm} - (R|\Psi_\pm|^2 + \Gamma_R)X_\pm - \Gamma_s (X_\pm - X_\mp).
\end{align}
\end{subequations}
Here, $\Psi_\pm$ and $X_\pm$ are the condensate fields and reservoir densities for the two circular polarization components, and $P_\pm$ is the nonresonant pump. The polariton effective mass is $m_p=0.35\,\mathrm{meV\,ps^2\,\mu m^{-2}}$. The interaction strengths are $\alpha_1=3.3\,\mathrm{\mu eV\,\mu m^2}$ for copolarized polaritons and $\alpha_2=-\alpha_1/5$ for oppositely polarized polaritons. The condensate–reservoir interaction is characterized by $g_R=2\alpha_1$, while $G=66\,\mathrm{\mu eV\,\mu m^2\,ps}$ characterizes the energy shift induced by the optically dark reservoir. The polariton and reservoir decay rates are $\Gamma=0.2\,\mathrm{ps}^{-1}$ and $\Gamma_R=1/5.5\,\mathrm{ps}^{-1}$, respectively, and the scattering rate into the condensate is characterized by $\hbar R=33\,\mathrm{\mu eV\,\mu m^2}$. In addition, we introduce the phenomenological energy relaxation $\Lambda=0.05$~\cite{solnyshkov2014hybrid}. The remaining parameters follow the experimental values reported in Ref.~\cite{cookson2021geometric}, with the spin relaxation rate $\Gamma_s=\Gamma/2$ and the TE–TM splitting parameter $\hbar^2\Delta_{LT}=-0.03\,\mathrm{meV\,\mu m^2}$ from Ref.~\cite{gnusov2021all}.

\begin{figure}[!tb]
\centering
\includegraphics[width=\linewidth]{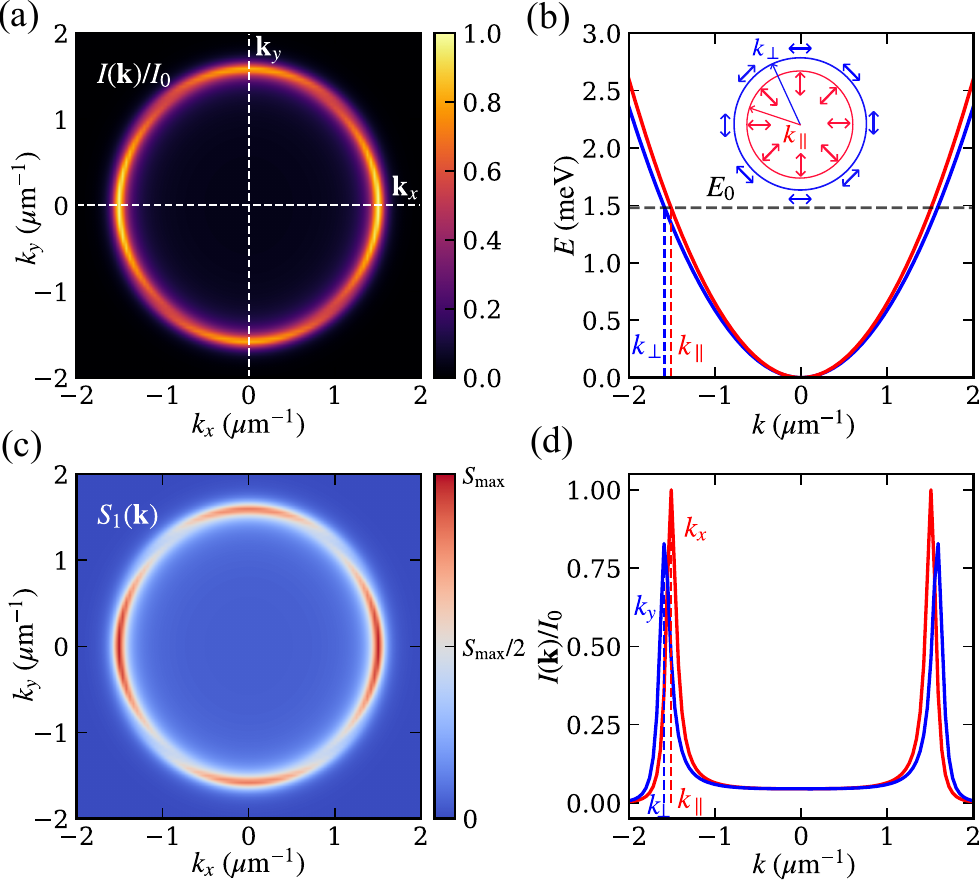}
\caption{(a) Momentum-space density $I(\mathbf{k})=|\Psi(k_x,k_y)|^2$ of a horizontally polarized ballistic condensate, normalized to $I_0=\max[ I(\mathbf{k})]$. The pump width is $w=2\,\mu$m, while the peak strength of the pump is $P_0=20P_{th}$ with $P_{th}=\Gamma\Gamma_R/R$ being the homogeneous condensation threshold. (b) Linear polariton dispersion in the presence of TE--TM splitting on a homogeneous background far from the pump spot. The horizontal dashed line marks the blueshifted condensate energy $E_0$. The corresponding wave vectors are $k_\parallel\approx1.51\,\mu\mathrm{m}^{-1}$ and $k_\perp\approx1.59\,\mu\mathrm{m}^{-1}$. The inset shows the isofrequency contours of the two linearly polarized eigenmodes: the polarization is radial on the inner contour, corresponding to $k_\parallel$, and tangential on the outer contour, corresponding to $k_\perp$. (c) Momentum-space distribution of the Stokes parameter $S_1(\mathbf{k})=2\operatorname{Re}[\Psi_+(\mathbf{k})\Psi_-^*(\mathbf{k})]$. (d) Normalized density profiles along the $k_x$ axis (red solid curve) and the $k_y$ axis (blue solid curve), corresponding to the white dashed lines in panel (a). Vertical dashed lines mark $k_\parallel$ and $k_\perp$.}
\label{fig_memory_1}
\end{figure}

To elucidate the origin of bistability in a pair of condensates, we first consider a single condensate, focusing on its spatially extended tails through which it interacts with its neighbors. We consider a localized, axially symmetric, linearly polarized pump and choose a Gaussian profile for concreteness:
\begin{equation}
P_\pm=P(x,y)=P_0e^{-(x^2+y^2)/w^2},
\label{single_spot_pump}
\end{equation}
where $w$ is the pump width. A narrow, intense pump creates a so-called ballistic condensate whose losses are dominated by polariton outflow~\cite{topfer2020time,utesov2025universal}. The resulting extended tails of the condensate field mediate time-delayed coupling and synchronization with adjacent condensates. A linearly polarized nonresonant pump produces a linearly polarized condensate without transferring its polarization direction~\cite{gnusov2020optical}. Therefore, for an axially symmetric pump that selects no in-plane direction, there is a continuous family of degenerate states with arbitrary orientations of linear polarization. 

Figure~\ref{fig_memory_1}(a) shows the momentum-space density of a horizontally polarized condensate computed from Eq.~\eqref{GP}. Its ring-like structure is dominated by the extended ballistic tails, where the condensate density and the pump are low and the polariton dynamics is essentially linear. In this regime, the TE–TM splitting gives rise to two parabolic dispersion branches [Fig.~\ref{fig_memory_1}(b)], polarized parallel and perpendicular to the wave vector, with effective masses $m_{\parallel,\perp}^{-1}=m_p^{-1}\mp2\Delta_{LT}$. Consequently, at the condensate energy $E_0$, the two waves propagate away from the condensate with different wave vectors $k_\parallel$ and $k_\perp$. The resulting polarization–momentum locking is illustrated by the isofrequency contours in the inset of Fig.~\ref{fig_memory_1}(b). For the horizontally polarized condensate, the waves propagating along the $x$ axis belong to the parallel branch, while those propagating along the $y$ axis belong to the perpendicular branch. This polarization distribution is shown in Fig.~\ref{fig_memory_1}(c) through the Stokes parameter $S_1=2\operatorname{Re}[\Psi_+(\mathbf{k})\Psi_-^*(\mathbf{k})]$, the difference between the horizontal and vertical polarization intensities. The corresponding density profiles along the $k_x$ and $k_y$ axes show peaks near $k_\parallel$ and $k_\perp$, respectively [Fig.~\ref{fig_memory_1}(d)]. For a vertically polarized condensate, the wave vectors along these orthogonal directions are interchanged.

\begin{figure}[!tb]
\centering
\includegraphics[width=\linewidth]{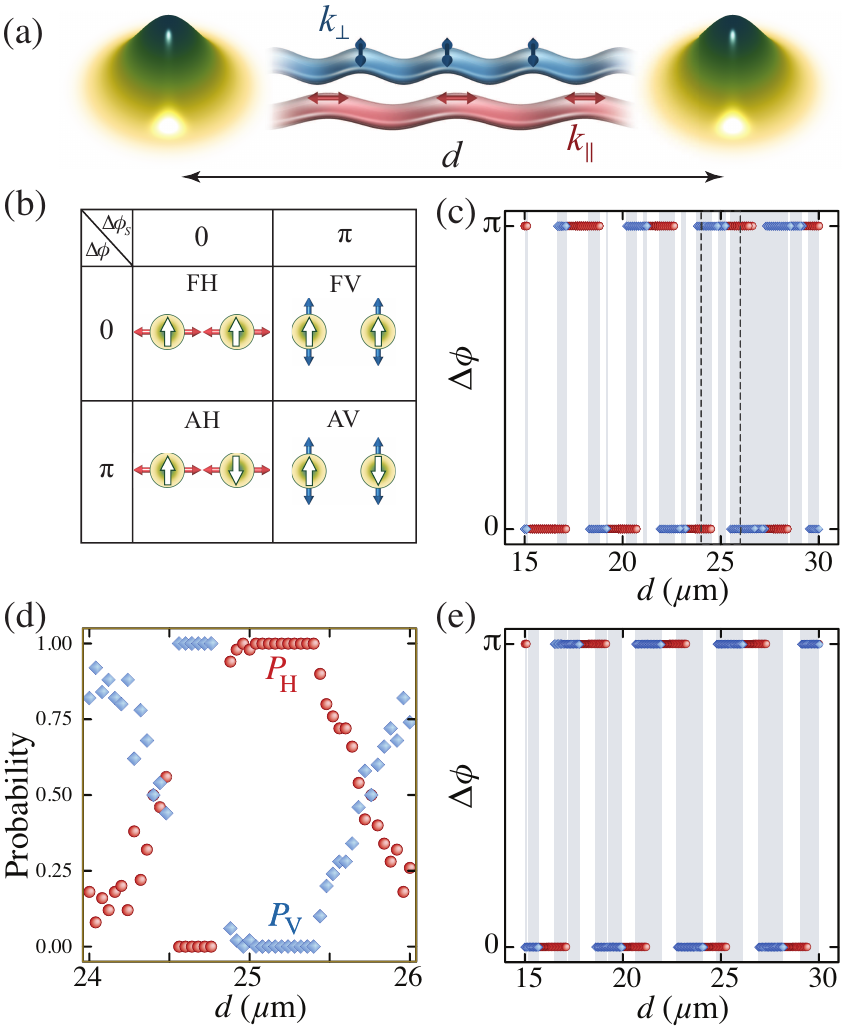}
\caption{(a) Schematic of two interacting polarized polariton condensates. Their coupling is mediated by propagating polaritons with  vertical polarization (V, transverse waves, $\perp$) or horizontal polarization (H, longitudinal waves, $\parallel$) .  These waves propagate at the condensate energy with different wave vectors and accumulate different phases between the spots. (b) The four possible stationary configurations of the dyad, classified by the polarization phase difference $\Delta\phi_S$ and the inter-spot phase difference $\Delta\phi$. Red and blue double-headed arrows indicate horizontal and vertical polarizations, respectively. White arrows inside the condensate spots schematically illustrate the spin orientations corresponding to the ferromagnetic and antiferromagnetic configurations, following the analogy with spin-$1/2$ systems~\cite{berloff2017realizing,Kudlis2025}. (c) Stationary inter-spot phase difference $\Delta\phi$ as a function of the inter-spot distance $d$, obtained from two-dimensional simulations of Eq.~\eqref{GP} with phase-masked initial conditions. Blue diamonds denote stationary states with vertical polarization, while red dots correspond to horizontal polarization. Grey shading indicates regions of bistability between the two polarizations. (d) Probability of formation of H-polarized states (red dots) and V-polarized states (blue diamonds) from random initial conditions, estimated from 50 realizations at each distance. The range $24\,\mu\mathrm{m}\leq d\leq26\,\mu\mathrm{m}$ is marked by vertical dashed lines in panel (c). (e) Stationary inter-spot phase difference $\Delta\phi$ predicted by the effective model of time-delayed coupled oscillators~\eqref{mode_EQ_circular}. The parameters of Eq.~\eqref{mode_EQ_circular} are $p=3.5$, $g\sim g_R/(\hbar R)=0.2$, $\alpha=g/2$, $J_0^H=0.1$, $J_0^V=0.08$, and $\phi_0=1$.}
\label{fig_memory_2}
\end{figure}

\textit{Synchronization of linearly polarized condensates}.---The polarization structure of the ballistic tails governs the synchronization of neighboring condensates. To examine this effect, we consider a condensate dyad created by a two-spot pump profile: $P_\pm=P(x-d/2,y)+P(x+d/2,y)$, where $P(x,y)$ is given by Eq.~\eqref{single_spot_pump} [Fig.~\ref{fig_memory_2}(a)]. Upon synchronization, the two condensates acquire a common linear polarization, oriented either horizontally (H), along the axis connecting the spots, or vertically (V), perpendicular to it~\cite{Kudlis2025}. As in the unpolarized case~\cite{ohadi2016nontrivial,berloff2017realizing}, the phase difference between the synchronized condensates can be either $0$ or $\pi$, depending on their separation.

To parametrize the resulting configurations, we denote the phases of the circular polarization components by $\phi_j^\pm$, where $j=1,2$ labels the condensate. The common polarization direction is determined by the phase difference $\Delta\phi_S=\phi_j^+-\phi_j^-$ ($0$ for H and $\pi$ for V polarization in a dyad aligned along the $x$ axis), while the synchronization regime is described by the inter-spot phase difference $\Delta\phi=\phi_1^+-\phi_2^+=\phi_1^--\phi_2^-$. Following the analogy with a spin-$1/2$ problem~\cite{berloff2017realizing,Kudlis2025}, we refer to the in-phase configuration with $\Delta\phi=0$ as ferromagnetic (F), and to the out-of-phase configuration with $\Delta\phi=\pi$ as antiferromagnetic (A). The four resulting states are therefore denoted FH, FV, AH, and AV -- see Fig.~\ref{fig_memory_2}(b).

Which of these states forms depends on the competition between the H and V polarizations during the buildup of the condensate. Within each spot, they compete through depletion of the reservoir. More importantly, the coupling between the spots depends on their separation and on the wave vector of the corresponding ballistic tails, and is therefore different for the two polarizations. Together, these effects determine which configuration wins the competition.


To study the synchronization regimes, we perform a series of numerical simulations of the GP equation~\eqref{GP}. First, we investigate the stability of the predicted dyad states. To do this, we generate a random noise profile for the $\sigma_+$ component in the left half-plane and mirror it to the right half-plane with a phase shift $\Delta\phi$. The $\sigma_-$ component is then initialized in both half-planes with an additional phase shift $\Delta\phi_S$. By choosing $\Delta\phi$ and $\Delta\phi_S$ equal to either $0$ or $\pi$, we prepare initial conditions for each of the four target configurations.

Figure~\ref{fig_memory_2}(c) shows the stationary states reached from different random realizations of the phase-masked initial conditions as a function of the inter-spot distance $d$. The simulations reveal extended regions of bistability exclusively between H- and V-polarized configurations, while their inter-spot phase differences can be either identical or differ by $\pi$.

To establish whether these states can form spontaneously, we repeat the simulations starting from purely random low-intensity fields. The condensates again evolve toward one of the four configurations identified above, exhibiting bistability over a wide range of inter-spot distances. In addition, this approach gives access to the formation probabilities and their dependence on the inter-spot distance. A strong imbalance between these probabilities indicates the dominance of one state over the other. For memory applications, it is therefore of interest to consider regimes where neither state dominates. An example of such a regime, where the two polarizations form with comparable probabilities, is shown in Fig.~\ref{fig_memory_2}(d).

To gain insight into the synchronization dynamics, we adopt a minimal model of coupled Stuart--Landau oscillators~\cite{ohadi2015spontaneous, topfer2020time, lagoudakis2017polariton}, neglecting the weak cross-spin interaction and spin relaxation, whose effects on linearly polarized condensates we have verified to be small. Within this approach, each spot is described by the complex polariton field amplitudes $\psi_{1,2}^{\sigma}$, where $\sigma$ specifies the polarization state. 
The evolution of an isolated condensate is described by:
\begin{equation}\label{eq_single_amplitude}
    \partial_t\psi^{\pm}=
\left[
\frac{p(1-ig)}{1+|\psi^{\pm}|^2}
-1-i\alpha|\psi^{\pm}|^2
\right]\psi^{\pm},
\end{equation}
where $p$ is the normalized pumping strength, $g$ the reservoir-induced blue-shift strength, and $\alpha$ the normalized interaction strength between circularly polarized polaritons.
Since the coupling between two spots is mediated by linearly polarized waves with different wave vectors, it is natural to describe it in the basis $\psi_j^{H,V}=(\psi_j^+\pm\psi_j^-)/\sqrt{2}$, where H and V denote polarizations parallel and perpendicular to the dyad axis, respectively:
\begin{equation}\label{eq_coupling_lin}
\partial_t\psi_{1,2}^{H,V}(t) \propto J_{H,V}(d)\,\psi_{2,1}^{H,V}(t-\tau_{H,V}),
\end{equation}
where $\tau_H$ and $\tau_V$ are two different phase delays gathered by $H$ and $V$ waves, respectively.

Following Refs.~\cite{topfer2020time, osipov2026synchronization, gnusov2021all}, we parameterize the inter-spot coupling strength as $J_{H,V}(d)=J_0^{H,V}\left|H_0^{(1)}(k_{H,V}d)\right|e^{i\phi_0}$, where $H_0^{(1)}$ is the zeroth-order Hankel function of the first kind, describing the decay away from the spot. The real parts of the complex wave vectors $k_H=k_\parallel+i\kappa$ and $k_V=k_\perp+i\kappa$ are determined by the plane-wave dispersion at the condensate frequency [Fig.~\ref{fig_memory_1}(b)], while a common imaginary part $\kappa=0.015\,\mu\mathrm{m}^{-1}$ accounts for the decay of the condensate tails. To reproduce the dominance of horizontally polarized states in Fig.~\ref{fig_memory_2}(c), we take $J_0^V<J_0^H$, while the residual phase $\phi_0=1$ further improves agreement with the 2D simulations.

For coupling that is weak compared to the self-interaction energy, we estimate the phase delays as $\tau_{H,V}=k_{\parallel,\perp}d/\omega_0$, where $\omega_0$ is the frequency of an isolated condensate. We then introduce the envelopes $a^{H,V}$ by writing $\psi^{H,V}(t)=a^{H,V}(t)e^{-i\omega_0t}$, and assume that they vary little over the interval $|\Delta\tau|$, where $\Delta\tau=(\tau_H-\tau_V)/2$. The delayed amplitudes can then be approximated by $\psi^{H,V}(t-\tau_{H,V})\simeq e^{\pm i\omega_0\Delta\tau}\psi^{H,V}(t-\tau)$, where $\tau=(\tau_H+\tau_V)/2$. Transforming \eqref{eq_coupling_lin} to the circular basis together with Eq.~\eqref{eq_single_amplitude} thus yields
\begin{equation}
\begin{aligned}
\partial_t\psi_{1,2}^{\pm}(t)
={}&
\left[
\frac{p(1-ig)}{1+|\psi_{1,2}^{\pm}|^2}
-1-i\alpha|\psi_{1,2}^{\pm}|^2
\right]\psi_{1,2}^{\pm}(t)\\
&+J\psi_{2,1}^{\pm}(t-\tau)
+\delta J\psi_{2,1}^{\mp}(t-\tau),
\end{aligned}
\label{mode_EQ_circular}
\end{equation}
where the interaction is governed by the direct coupling $J=(J_He^{i\omega_0\Delta\tau}+J_Ve^{-i\omega_0\Delta\tau})/2$ and the spin-flip coupling $\delta J=(J_He^{i\omega_0\Delta\tau}-J_Ve^{-i\omega_0\Delta\tau})/2$. Note that for a dyad inclined by $\theta_{12}$ to the $x$-axis, the spin-flip terms acquire factors $e^{\mp2i\theta_{12}}$, which set the polarization orientation~\cite{Kudlis2025}.

To analyze the stability of the stationary solutions of Eq.~\eqref{mode_EQ_circular}, we further expand the envelopes over the common delay, $a(t-\tau)\simeq a(t)-\tau\partial_ta(t)$. In the weak-coupling limit, it yields $\psi(t-\tau)\simeq e^{i\omega_0\tau}[\psi(t)-\tau(\partial_t+i\omega_0)\psi(t)]$, where the factor $e^{i\omega_0\tau}$ retains the phase accumulated over the delay at $\omega_0=g+\alpha(p-1)$, and the derivative term accounts for the change in the envelope over the same interval. We use the resulting equations to find steady states and calculate their Lyapunov exponents, restricting attention to FH, FV, AH, and AV solutions. These configurations are parameterized by $\psi_1^+=\psi_0e^{-i\omega t}$, $\psi_1^-=e^{-i\Delta\phi_S}\psi_1^+$, and $\psi_2^\pm=e^{-i\Delta\phi}\psi_1^\pm$, with $\Delta\phi,\Delta\phi_S\in\{0,\pi\}$ (see Supplemental Material~\cite{[{See Supplemental Material at [URL], which gives some additional details}]SM}). The stability analysis was further verified by direct numerical simulations of Eq.~\eqref{mode_EQ_circular}, starting from perturbed stationary states.

The stability analysis [Fig.~\ref{fig_memory_2}(e)] qualitatively reproduces the 2D simulations, including bistability and the alternation between in-phase and anti-phase synchronization for both polarizations. However, the agreement impairs at larger distances, where the model does not fully capture the widening of the bistability intervals. These discrepancies likely arise from the delay expansion and interaction-induced frequency shifts, which can modify the coupling phases and the bistability regions. However, neglecting the envelope delay almost eliminates the bistability regions altogether (see~\cite{SM}).
\begin{figure*}[!tb]
\centering
\includegraphics[width=0.85\linewidth]{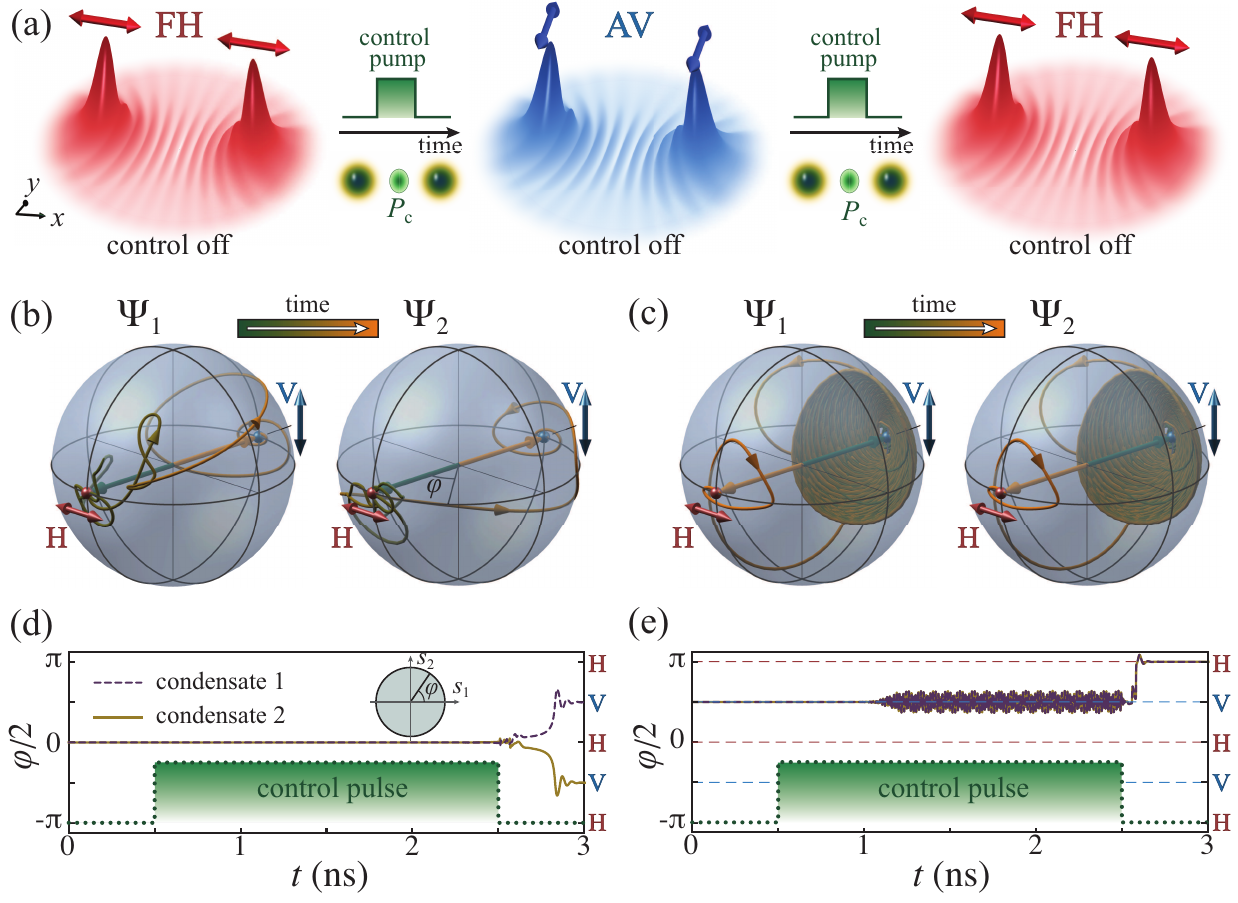}

\caption{(a) Schematic of the optical memory based on two interacting polarized exciton-polariton condensates. Control pulses  with an elliptical spatial profile, applied between the spots, switch the dyad from the FH configuration to AV and back. (b), (c) Trajectories of the polarization states of the two condensates on the Poincaré sphere during switching from FH to AV and from AV to FH, respectively. The trajectory color changes from green to orange with time, while arrows of the same colors from the center of each sphere indicate the initial and final polarization states, respectively. (d), (e) Corresponding evolution of  the real-space orientation angle $\varphi/2$ of the major axis of the polarization ellipse, measured from the horizontal direction, for condensate 1 (purple dashed line) and condensate 2 (solid yellow line). Here, $\varphi$ is the azimuthal angle in the $S_1$–$S_2$ plane, as illustrated in panel (b) and in the inset. Note that the orientation of the ellipse axis is defined modulo $\pi$. Therefore angles $0$ and $\pm\pi$ correspond to horizontal polarization, while $+\pi/2$ and $-\pi/2$ correspond to vertical polarization. The green shaded area illustrates the control pulse. The simulations use an inter-spot distance $d=24.55\,\mu\mathrm{m}$, a control pump ellipticity $\varepsilon=1.2$ and the pulse duration $t_f-t_s = 2$~ns. For both transitions, the peak intensity is $P_\mathrm{c}^0=13P_{\mathrm{th}}$.
}
\label{fig_memory_4}
\end{figure*}

\textit{Optical memory}.---The polarization bistability demonstrated above provides the basis for an all-optical memory. We encode the bit in the H- and V-polarized states of the dyad and switch between them by temporarily modifying the coupling delay. To this end, we apply a nonresonant control pulse between the condensates, where it affects the propagation of the ballistic tails. A similar pump geometry has been used experimentally to control the relative phase of coupled condensates~\cite{alyatkin2020optical}.

Figure~\ref{fig_memory_4}(a) illustrates the protocol for two coexisting configurations, FH and AV. The control pulse switches the system from one configuration to the other, which persists after the pulse is removed. A second pulse of the same intensity switches the system back. This persistent change distinguishes the present bistable system from the unpolarized condensates considered in Ref.~\cite{alyatkin2020optical}, where the initial phase configuration is restored after the control pump is switched off.

For the numerical demonstration, we use an elliptically shaped control pump
\begin{equation}
P_{\mathrm{c}}(\mathbf{r},t)=P_{\mathrm{c}}^0
\exp\left(-\frac{x^2}{w^2}-\frac{y^2}{(\varepsilon w)^2}\right)
\left[\Theta(t-t_s)-\Theta(t-t_f)\right],
\end{equation}
where $\varepsilon$ sets the ellipticity, $t_f-t_s$ is the pulse duration, and $\Theta$ is the Heaviside step function. A control pulse switches the dyad from FH to AV, while a second pulse restores the FH state. The polarization trajectories on the Poincaré sphere and the corresponding evolution of the polarization inclination angle $\varphi/2$ illustrate the response of both condensates during the direct [Figs.~\ref{fig_memory_4}(b) and \ref{fig_memory_4}(d)] and reverse [Figs.~\ref{fig_memory_4}(c) and \ref{fig_memory_4}(e)] transitions.

The stored state can be read out through the normalized Stokes parameter $s_1=S_1/S_0$. At the condensate maxima, $s_1=1$ for the H-polarized state and $s_1=-1$ for the V-polarized state. The spatially integrated polarization remains high, with $\langle S_1\rangle/\langle S_0\rangle\approx0.92$ for FH and $\langle S_1\rangle/\langle S_0\rangle\approx-0.92$ for AV, enabling polarization-sensitive optical readout. Both states are stable against moderate noise in our simulations.   We note that switching can also be achieved with shorter polarized resonant pulses, but this requires an additional resonant pump   (see~\cite{SM}).

\textit{Conclusion}.---We have proposed an all-optical memory based on polarization bistability in a pair of coupled polariton condensates. The bit is encoded in two stable states with orthogonal linear polarizations and switched by nonresonant control pulses. Once written, the selected state persists after the pulse is removed, while its polarization provides a direct optical readout.

The bistability arises from the interplay of polarization-dependent coupling and nonequilibrium synchronization. Our effective model shows that the delay associated with ballistic propagation is essential for capturing this behavior. Thus, a minimal condensate pair combines the collective dynamics needed for information storage with a polarization degree of freedom that makes the stored state accessible without phase-sensitive measurements.

The simplicity of the switching and readout scheme makes this platform promising for integrated all-optical computing and reconfigurable neuromorphic architectures. More broadly, extending the interplay of synchronization and polarization to condensate networks offers opportunities to explore spin-selective coupling, topological textures, and frustrated magnetism in driven-dissipative systems.

\textit{Acknowledgments.} The work was supported by the Russian Science Foundation grant No. 25-72-20029.
IGS was supported by the National Natural Science Foundation of China (NSFC) under Grant No.~W2532001. A.\,K.\ was supported by the Icelandic Research Fund (Grant No.~2410550).

\bibliographystyle{apsrev4-2}
\bibliography{references}

\end{document}


\title{Supplemental material for \\
\textit{Binarized optical memory on a dyad of polarized non-equilibrium exciton-polariton condensates}}

\author{A.~N.~Osipov}
\affiliation{Department of Physics, ITMO University, Saint~Petersburg 197101, Russia}

\author{I.~Yu.~Chestnov}
\affiliation{Department of Physics, ITMO University, Saint~Petersburg 197101, Russia}

\author{A.~Kudlis}
\affiliation{Science Institute, University of Iceland, Dunhagi 3, IS-107 Reykjavik, Iceland}

\author{P. G. Lagoudakis}
\affiliation{Hybrid Photonics laboratory, Skolkovo institute of Science and technology, territory of innovation center Skolkovo, Bolshoy Boulevard 30, Building 1, Moscow 121205,
Russia.}

\author{I.~A.~Shelykh}
\affiliation{Science Institute, University of Iceland, Dunhagi 3, IS-107 Reykjavik, Iceland}

\author{I.~G.~Savenko}
\affiliation{Guangdong Technion -- Israel Institute of Technology, 241 Daxue Road, Shantou, Guangdong, China, 515063}

\author{A.~V.~Yulin}
\affiliation{Department of Physics, ITMO University, Saint~Petersburg 197101, Russia}

\maketitle

\section*{Stability analysis for time-delayed Stuart-Landau equations}

In this section, we describe the stability analysis of the FH, FV, AH, and AV configurations using the effective time-delayed Stuart--Landau model. We apply the slow-envelope approximation introduced in the main text to the time-delayed coupling terms,
\begin{equation}
\psi(t-\tau)\approx e^{i\omega_0\tau}
\left[\psi(t)-\tau(\partial_t+i\omega_0)\psi(t)\right],
\end{equation}
where $\omega_0=g+\alpha(p-1)$ is the frequency of an isolated condensate. This approximation retains the phase accumulated at $\omega_0$ and expands the slowly varying envelope to first order in $\tau$. In the weak-coupling regime, $|J|\tau\ll1$ and $|\delta J|\tau\ll1$, the frequency shift satisfies $(\omega-\omega_0)\tau=O(J\tau,\delta J\tau)$.

We look for phase-locked stationary solutions with stationary polarization. We parametrize the FH, FV, AH, and AV configurations using two sign parameters $\eta_1,\eta_2=\pm 1$:
\begin{equation}
\begin{aligned}
\psi_1^+(t) &= \sqrt{I_0}e^{-i\omega t},\\
\psi_1^- &= \eta_2\psi_1^+,\\
\psi_2^+ &= \eta_1\psi_1^+,\\
\psi_2^- &= \eta_1\eta_2\psi_1^+.
\end{aligned}
\end{equation}
Here $\eta_1=e^{-i\Delta\phi}=\pm1$ corresponds to the ferromagnetic and antiferromagnetic configurations, respectively, and $\eta_2=e^{-i\Delta\phi_S}=\pm1$ corresponds to the horizontal and vertical polarizations, respectively.

Substituting this ansatz into the expanded equations yields the following equations for the stationary intensity and frequency:
\begin{align}
\frac{p}{1+I_0}
=1-\operatorname{Re}(\mathcal K)
+\operatorname{Im}(\mathcal K)(\omega-\omega_0)\tau,
\label{I_eq}
\\
\omega
=\alpha I_0+g\frac{p}{1+I_0}
-\operatorname{Im}(\mathcal K)
-\operatorname{Re}(\mathcal K)(\omega-\omega_0)\tau,
\label{omega_eq}
\end{align}
where the effective complex coupling is $\mathcal K=(\eta_1J(d)+\eta_1\eta_2\delta J(d))e^{i\omega_0\tau}$. For $\operatorname{Im}(\mathcal K)\ne0$, the frequency $\omega$ can be expressed as a function of the intensity $I_0$ from Eq.~\eqref{I_eq}. Substituting this expression into Eq.~\eqref{omega_eq} yields a quadratic equation for $I_0$. For $\operatorname{Im}(\mathcal K)=0$, $I_0$ can be determined directly from Eq.~\eqref{I_eq}.

To study the dynamical stability of these stationary solutions, we introduce small perturbations to the steady state:
\begin{equation}
\begin{aligned}
\psi_1^+(t)&=\left(\sqrt{I_0}+\delta\psi_1^+(t)\right)e^{-i\omega t},\\
\psi_1^-(t)&=\left(\eta_2\sqrt{I_0}+\delta\psi_1^-(t)\right)e^{-i\omega t},\\
\psi_2^+(t)&=\left(\eta_1\sqrt{I_0}+\delta\psi_2^+(t)\right)e^{-i\omega t},\\
\psi_2^-(t)&=\left(\eta_1\eta_2\sqrt{I_0}+\delta\psi_2^-(t)\right)e^{-i\omega t}.
\end{aligned}
\end{equation}
The real and imaginary parts of the four complex perturbations form an eight-dimensional vector $\delta\bm{\psi}$. The first-order delay expansion produces time derivatives of the coupled amplitudes, so the linearized system takes the form of a generalized eigenvalue problem:
\begin{equation}
\mathbf M_{\mathrm{LHS}}\partial_t\delta\bm{\psi}
=\mathbf M_{\mathrm{RHS}}\delta\bm{\psi},
\end{equation}
where $\mathbf M_{\mathrm{LHS}}=\mathbf I+\tau\mathbf S_{0,\mathrm{rot}}$. Here, $\mathbf I$ is the $8\times8$ identity matrix, and $\mathbf S_{0,\mathrm{rot}}$ contains the spatial coupling matrices multiplied by the phase factor $e^{i\omega_0\tau}$.

The right-hand side matrix $\mathbf M_{\mathrm{RHS}}=\mathbf M_0+\mathbf S_{0,\mathrm{rot}}+\mathbf S_{0,\tau}$ contains $\mathbf M_0$ --  the local nonlinear derivatives evaluated at $I_0$, the rotated spatial coupling terms $\mathbf S_{0,\mathrm{rot}}$, and the phase-shifted frequency corrections arising from the derivative expansion $\mathbf S_{0,\tau}$. The real parts of the generalized eigenvalues determine the growth or decay of perturbations. Stability requires all non-neutral eigenvalues to have negative real parts.

\begin{figure}[!h]
\centering
\includegraphics[width=0.6\linewidth]{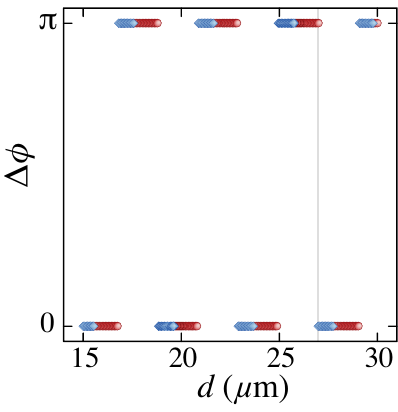}
\caption{Stationary-state phase difference $\Delta\phi$ between two polarized condensate spots as a function of distance $d$, calculated using the effective model with the delay of the envelope neglected and the phase factor $e^{i\omega_0\tau}$ retained.}
\label{fig_memory_SM2}
\end{figure}

To examine the role of the delay in the bistability of the interacting condensates, we repeat the stability analysis while neglecting the delay of the envelope. This corresponds to the approximation $\psi(t-\tau)\approx e^{i\omega_0\tau}\psi(t)$, which retains only the phase accumulated at $\omega_0$. Figure~\ref{fig_memory_SM2} shows the resulting stationary-state phase differences $\Delta\phi$ for various inter-spot distances $d$. Neglecting the envelope delay almost eliminates the intervals in which both polarizations are stable. It also alters the spatial period of the alternation between synchronization regimes and the phase difference realized at a given distance. Thus, the time-delayed coupling is key to explaining the bistability in a dyad of spin-polarized polariton condensates.

\section*{Alternative control-pump configuration}

Here we modify Eq.~(1) from the main text by adding a polarized resonant pumping term:
\begin{align}
    &i\hbar\partial_t \Psi_{\pm} = \Big[(1-i\Lambda)\frac{-\hbar^2\bm{\hat{\nabla}}^2}{2 m_p}  + g_R X_\pm +GP_{\pm} +\alpha_1|\Psi_{\pm}|^2 \notag \\ 
    &+\alpha_2|\Psi_{\mp}|^2 +\frac{i\hbar}{2}(RX_{\pm} - \Gamma)\Big]\Psi_\pm - \Delta_{LT}(\hat{p}_x\mp i\hat{p}_y)^2\Psi_{\mp} \notag
    \\&+i\hbar f_\pm e^{-i\omega_f t}, 
    \label{GP_res}
\end{align}
where $f_+ = f_- = f$ for H-polarized resonant pumping and $f_+ = -f_- = f$ for the V-polarized case, and $\hbar\omega_f = 1.5$~meV is the single-condensate resonant energy.

\begin{figure}[!tb]
\centering
\includegraphics[width=0.7\linewidth]{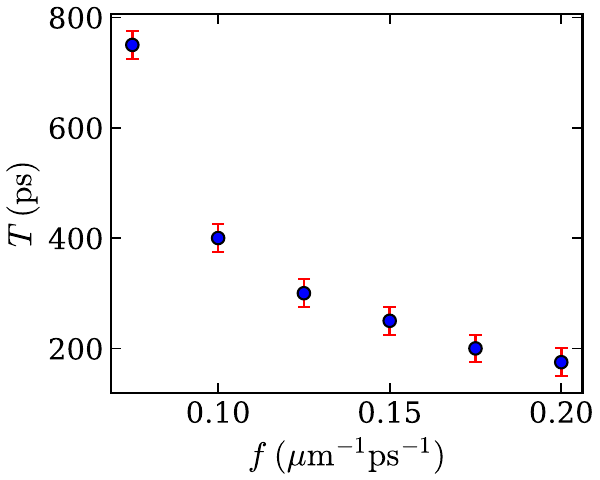}
\caption{Dependence of the required resonant pump pulse duration $T$ on the pumping amplitude $f$ for successful switching between stationary configurations. The error bars indicate an uncertainty of $\Delta T = 25$~ps.}
\label{fig_memory_5}
\end{figure}

Figure~\ref{fig_memory_5} shows the dependence of the required resonant pump pulse duration $T$ on the pumping amplitude $f$. In this numerical experiment, the resonant pulse is switched on at a time $t_s$ (once the initial FH or AV configuration is fully established) and is switched off at $t_f = t_s + T$. The inter-spot distance and the general setup are the same as those used for Fig.~3 in the main text. As shown in the plot, the required switching time $T$ increases rapidly as the resonant pump amplitude decreases toward a critical value of $f \approx 0.075~\mu\mathrm{m}^{-1}\mathrm{ps}^{-1}$. Conversely, for stronger pumping amplitudes, the switching time decreases and appears to saturate at approximately $T \approx 175$~ps near $f = 0.20~\mu\mathrm{m}^{-1}\mathrm{ps}^{-1}$.
